\documentclass[11pt]{article}
\usepackage[journal=jcap,stage=submission]{jsty3-author}

\usepackage{amsmath,amssymb,bm,physics}
\usepackage{graphicx,booktabs,multirow,tabularx}
\usepackage{xcolor}
\usepackage[normalem]{ulem}
\AtBeginDocument{\nolinenumbers}

\newcommand{\yuqi}[1]{#1}
\newcommand{\hmpc}{\ensuremath{h^{-1}\,\mathrm{Mpc}}}
\newcommand{\hgpc}{\ensuremath{h^{-1}\,\mathrm{Gpc}}}

\newenvironment{widefigure}
  {\begin{figure}[tbp]\centering}{\end{figure}}
\newenvironment{columnfigure}
  {\begin{figure}[!tbp]\centering}{\end{figure}}
\newenvironment{papertable}
  {\begin{table}[!tp]\centering}{\end{table}}

\title{Fast Construction of Continuous Dark Matter Light Cones}

\author{a,b}{Yuqi Kang}
  {yuqi.kang@bnu.edu.cn}{0009-0007-2932-0437}

\author{a,b}{Bin Hu}
  {bhu@bnu.edu.cn}{0000-0001-5093-8118}

\author{c}{Yin Li}
  {eelregit@gmail.com}{0000-0002-0701-1410}

\affiliation{a}{Institute for Frontier in Astronomy and Astrophysics,
Beijing Normal University, Beijing, 102206, China}

\affiliation{b}{School of Physics and Astronomy,
Beijing Normal University, Beijing 100875, China}

\affiliation{c}{Department of Strategic \& Advanced Interdisciplinary Research,
Peng Cheng Laboratory, Shenzhen, Guangdong 518000, China
}

\abstract{
We present a method for constructing continuous matter light cones by predicting nonlinear particle displacements only in the regions sampled by a survey. These regions share a common initial displacement field, and matching particles across epochs allows us to interpolate their trajectories and locate their light-cone crossings. Each particle is assigned a redshift from its own crossing distance. We test the method with ten independent light cones extending from the observer to a source plane at $z_{\rm src}=2.5$. Their weak-lensing convergence maps retain power at $2\leq\ell_{\rm eff}\leq5$ that is strongly suppressed in the smaller periodically replicated boxes. Over $100\leq\ell_{\rm eff}\leq1000$, the ensemble-mean convergence bandpowers differ from those of the HalfDome reference simulations by less than $4\%$ in every bin. Our smoothed convergence maps show broad agreement with HalfDome in both their non-Gaussian one-point probability distributions and Minkowski functionals. \yuqi{For a cone containing $1.81\times10^9$ particles, we estimate a cost of approximately 68 CPU core-hours and 3 GPU hours, with the CPU cost amounting to about $1/28$ of the particle-count-scaled HalfDome benchmark. Reusing the initial conditions for the same realization reduces the cost to approximately 3 CPU core-hours and 3 GPU hours.}
}

\begin{document}
\raggedbottom

\section{Introduction}

The large-scale structure of the Universe provides one of the most powerful probes of fundamental physics. Measurements of galaxy clustering, weak gravitational lensing, and their cross-correlations have placed tight constraints on the standard $\Lambda$CDM cosmological model and opened new windows into the physics of dark matter, dark energy, neutrino masses, and the primordial Universe. Wide-area cosmological surveys, including DESI \citep{DESI:2016fyo}, Euclid \citep{Euclid:2024yrr}, and LSST \citep{LSST:2008ijt}, are designed to map cosmic structures over unprecedented volumes and redshift ranges. Fully exploiting these observations requires accurate theoretical predictions and large ensembles of realistic mock universes for covariance estimation, survey validation, and forward modeling.

High-resolution $N$-body simulations remain a primary numerical tool for predicting the nonlinear evolution of collisionless cold dark matter. Modern simulation projects, including the Millennium Simulation \citep{Croton:2005hbr}, IllustrisTNG \citep{Springel:2017tpz}, AbacusSummit \citep{Maksimova:2021ynf}, and FLAMINGO \citep{Schaye:2023jqv}, have modeled cosmic structure in large volumes at high resolution using gravitational and, in some cases, hydrodynamical calculations. However, the computational cost of such simulations increases rapidly with both simulation volume and resolution. For large ensembles of realistic mock universes, reusing a smaller periodic box reduces the cost, but structures repeat and modes with wavelengths longer than the box are absent. These modes correlate distant regions and modulate the growth of structure on smaller scales \citep{Bagla:2008ki,Takada:2013wfa,Li:2014sga}.

Several approaches have been used to reduce this cost. COLA and FastPM use relatively few particle-mesh time steps \citep{Tassev:2013pn,Feng:2016yqz}. Spatial COLA restricts the calculation to local volumes. A shared perturbation field supplies the large-scale environment for each volume \citep{Leclercq:2020nmz}, so only tiles intersecting the light cone need to be evolved \citep{Aubin2026sCOLA}. Neural emulators offer a way to restrict the calculation in time as well. They learn the mapping from initial to nonlinear particle displacements \citep{He:2018ggn,AlvesdeOliveira:2020yix,Jamieson:2022lqc}, and redshift-dependent models, including TUNeS, can evaluate that mapping at selected epochs \citep{Jamieson:2024fsp,Kang:2026fwq}. Regardless of how the regions are evolved, their initial conditions must sample a common large-scale field so that the phases of long-wavelength modes are consistent across the volume.

In this work, we combine a shared initial field with local displacement predictions to construct continuous matter light cones. We use Panphasia \citep{Jenkins:2013raa,Jenkins:2013nza} to define a Gaussian white-noise field over the full volume and MUSIC \citep{Hahn:2011uy} to compute locally refined Lagrangian displacements \citep{Scoccimarro:1997gr,Crocce:2006ve}. We then evolve each region with the pretrained emulator of Jamieson et al.~\cite{Jamieson:2024fsp} at the epochs bracketing the particles' light-cone crossings. A fixed ID lets us follow each particle across epochs to its light-cone crossing, where its mass is counted once. \yuqi{We validate the assembled initial field and particle trajectories, and compare the weak-lensing power spectra and non-Gaussian statistics with independent HalfDome maps. Periodically replicated boxes provide a separate test of how finite volume affects large-angle power.}

The paper is organized as follows. Section~\ref{sec:lc_method} describes the light-cone construction, and Section~\ref{sec:numerical_setup} introduces the numerical setup and comparison samples. Section~\ref{sec:analysis} examines the initial field and tests numerical consistency. Section~\ref{sec:result} presents the light cones, their weak-lensing statistics, and the computational cost. We conclude in Section~\ref{sec:conclusion}.

\providecommand{\hmpc}{\ensuremath{h^{-1}\,\mathrm{Mpc}}}
\providecommand{\hgpc}{\ensuremath{h^{-1}\,\mathrm{Gpc}}}
\providecommand{\dd}{\ensuremath{\mathrm{d}}}

\section{Method}
\label{sec:lc_method}

We generate the initial conditions for different regions of the light cone from a common parent field to preserve their shared long-wavelength modes. To construct this field, MUSIC first samples a single Panphasia realization of Gaussian white noise on a coarse grid spanning the full parent volume. It then refines the same realization to the emulator's native resolution only in the regions needed for the cone and their surrounding buffers. On these nested grids, MUSIC applies the cosmological transfer function to generate the initial density field and solves for the corresponding linear particle displacements. We extrapolate these displacements to $z=0$ and use them as input to the pretrained emulator of Jamieson et al.~\cite{Jamieson:2024fsp}, which predicts nonlinear displacements at successive redshifts. Matching particles across these predictions lets us interpolate each trajectory and locate its intersection with the observer's past light cone. Figure~\ref{fig:lc_workflow} summarizes this workflow.

\begin{widefigure}
 \includegraphics[width=\linewidth]{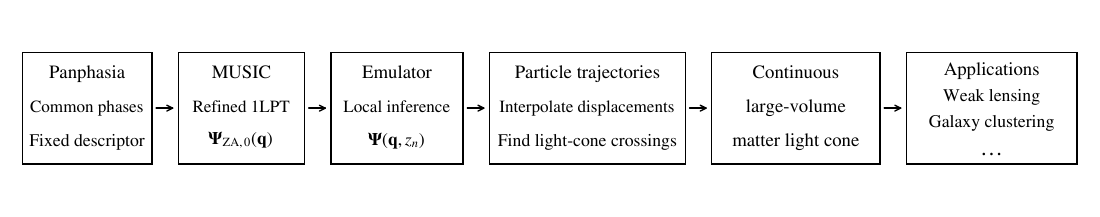}
 \caption{Construction of a continuous matter light cone. MUSIC samples a shared Panphasia realization, and the emulator predicts the particle displacements used to locate light-cone crossings.}
 \label{fig:lc_workflow}
\end{widefigure}

\subsection{Shared initial conditions and local displacement prediction}

We call the periodic cube of comoving side $L_{\rm p}$ the \emph{parent volume}. A single Panphasia descriptor specifies the hierarchical Gaussian white noise throughout this cube \citep{Jenkins:2013raa}. Applying the cosmological transfer function defines the \emph{parent field}, the linear matter density contrast over the full volume, extrapolated to $z=0$. Its fine structure is sampled only where we generate local initial conditions (ICs). We label particles by their Lagrangian coordinates $\bm q$ on the finest lattice, of spacing $\Delta q=L_{\rm p}/N_{\rm p}$ for $N_{\rm p}$ sites per side. These coordinates give each particle a global identifier even though we generate only parts of the fine lattice.

MUSIC \citep{Hahn:2011uy} applies the same transfer function on every level of the nested grid hierarchy. It then solves the Poisson equation for the first-order Lagrangian (1LPT) displacement potential, combining the contribution from the full parent grid with the finer structure resolved locally.

The emulator takes as the Zel'dovich approximation (ZA) displacement as the input, extrapolated to $z=0$ \citep{Zeldovich:1969sb}. For a particle whose MUSIC position at $z_{\rm ini}$ is $\bm x_{\rm 1LPT}$, this input is
\begin{equation}
 \bm\Psi_{\rm ZA,0}(\bm q)
 =\frac{\bm x_{\rm 1LPT}(\bm q,z_{\rm ini})-\bm q}{D(z_{\rm ini})} .
\end{equation}
Here $D(z)$ is the linear growth factor, normalized to $D(0)=1$, and the position difference is evaluated in unwrapped parent coordinates. The same displacement field supplies every epoch, so it can be computed once and stored for subsequent predictions.

Each local calculation needs information from outside the region it supplies to the cone (Fig.~\ref{fig:lc_margins}).
\yuqi{We request a $512^3$ fine-grid region from MUSIC and discard 32 cells on each side, leaving a $448^3$ core. These cores tile the parent field with a stride of 448 cells. The emulator's input halo is read from the assembled field. The 32-cell crop reduces boundary errors in the MUSIC solution, while the emulator obtains its 48-cell input halo from neighbouring cores in the assembled field.}

\yuqi{The requested MUSIC regions overlap, but the retained $448^3$ cores do not. An emulator tile spanning a core boundary therefore reads a unique initial displacement at every input site, just as neighbouring tiles do. We retain predictions only in the output core of each emulator tile, giving each particle one predicted position per epoch. The crop is assessed using separate overlap tests, these measurements are not repeated for each production region.}

\begin{widefigure}
 \begin{subfigure}[c]{.32\linewidth}
  \centering
  \includegraphics[width=\linewidth]{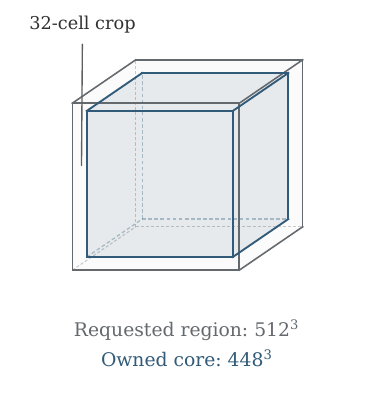}
  \caption{Generate and retain}
 \end{subfigure}\hfill
 \begin{subfigure}[c]{.32\linewidth}
  \centering
  \includegraphics[width=\linewidth]{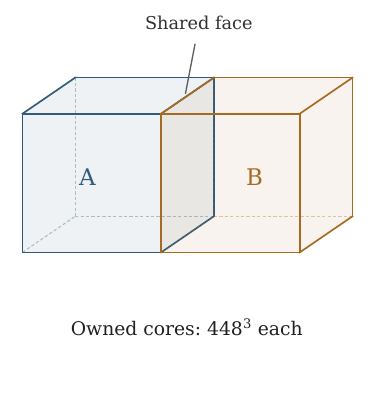}
  \caption{Compare and stitch}
 \end{subfigure}\hfill
 \begin{subfigure}[c]{.32\linewidth}
  \centering
  \includegraphics[width=\linewidth]{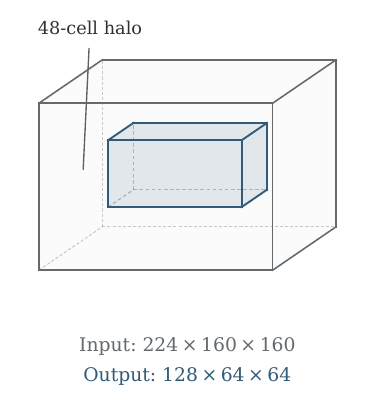}
  \caption{Read emulator input}
 \end{subfigure}
 \caption{Three-dimensional geometry from local initial conditions to emulator inputs. \yuqi{(a) A $512^3$ requested MUSIC region supplies its central $448^3$ core after a 32-cell crop on each face. (b) Adjacent $448^3$ cores meet at a common face. (c) The emulator reads a $224\times160\times160$ input from the assembled field to predict a $128\times64\times64$ output core, with a 48-cell halo on every side.}}
 \label{fig:lc_margins}
\end{widefigure}

Where two MUSIC regions overlap, we assign each site to a single region. An emulator tile that spans such a boundary therefore draws its inputs from the same assembled field as its neighbours. We retain predictions only in the core of each tile, giving each particle one predicted position per epoch.

We evolve this field with the pretrained model of Jamieson et al.~\cite{Jamieson:2024fsp}. The model predicts the nonlinear displacement of a particle from the ZA field in its neighbourhood $\mathcal N(\bm q)$, using the matter density parameter $\Omega_{\rm m}$ and the growth factor $D(z)$ to specify the evolution. Writing the local input as $\bm U_{\bm q}=\bm\Psi_{\rm ZA,0}|_{\mathcal N(\bm q)}$, the predicted displacement and position are
\begin{equation}
 \begin{aligned}
  \bm\Psi(\bm q,z)&=\mathcal E_{\theta}
       [\bm U_{\bm q};\Omega_{\rm m},D(z)],\\
  \bm x(\bm q,z)&=\bm q+\bm\Psi(\bm q,z).
 \end{aligned}
\end{equation}
Here $\theta$ denotes the pretrained weights, and $\mathcal E_\theta$ applies the growth scaling internally. At a trajectory node of redshift $z_n$, the displacement $\bm\Psi(\bm q,z_n)$ in Fig.~\ref{fig:lc_workflow} thus belongs to the same particle $\bm q$ as the initial input $\bm\Psi_{\rm ZA,0}(\bm q)$.

\subsection{Particle trajectories and light-cone intersections}
\label{sec:lc_crossings}

A particle crosses the light cone when its comoving distance from the observer equals the distance $\chi(z)=c\int_0^z\dd z'/H(z')$ corresponding to its redshift. Here $c$ is the speed of light and $H(z)$ is the expansion rate. We sample trajectories at 61 equally spaced distances $\chi_n$, with redshifts $z_n=z(\chi_n)$, giving 60 intervals from the observer to $z=2.5$. For an observer at $\bm x_{\rm obs}$, the crossing is the zero of
\begin{equation}
 F_{\bm q}(\chi)=\left|\bm x(\bm q,z(\chi))-\bm x_{\rm obs}\right|-\chi .
\end{equation}

Most tiles intersect the cone over only a short part of this distance range. We select any tile that can reach the cone after allowing for particle displacements. Within that tile, the ZA trajectories estimate the nearest and farthest crossings. Three fixed-point iterations and a $5\,\hmpc$ margin at either end give an initial range of nodes. The nonlinear endpoint predictions bracket a crossing when $F_{\bm q}\geq0$ at the nearer node and $F_{\bm q}<0$ at the farther one. Where necessary, we extend the range towards the observer or the outer radial limit before evaluating the intervening nodes.

Within each interval we match particles by ID and interpolate their displacements linearly in $\chi$. The crossing condition then gives a quadratic equation whose root we accept if it lies in $\chi_n\leq\chi<\chi_{n+1}$. We verify that $|\dd\bm\Psi/\dd\chi|<1$ on every segment, which makes $F_{\bm q}$ decrease along the trajectory and ensures that a particle crosses at most once. For each crossing within the observed sky area and radial range, we store the particle ID, comoving position and cosmological redshift $z(\chi)$. These crossing distances let us group the particles into radial shells after constructing the cone.

\subsection{Angular projection and Born convergence}

To map the matter overdensity in a radial shell $s$, we count the light-cone particles in each HEALPix pixel $p$ \citep{Gorski:2004by}. The shell boundaries $\chi_s^-$ and $\chi_s^+$ define its comoving volume per steradian, $V_s=[(\chi_s^+)^3-(\chi_s^-)^3]/3$. A pixel of solid angle $\Omega_p$ therefore samples a volume $V_{sp}=\Omega_p V_s$. If it contains $N_{sp}$ particles, its overdensity is
\begin{equation}
 \delta_{sp}=\frac{N_{sp}}{\bar n\,\Omega_p V_s}-1,
 \label{eq:lc_shell}
\end{equation}
where $\bar n=\Delta q^{-3}$ is the mean comoving particle number density.

Weak lensing integrates the density contrast over all foreground distances. For a source plane at $\chi_{\rm src}$, a particle at crossing distance $\chi_i$ contributes according to the Born lensing kernel $W_\kappa(\chi_i)$ \citep{Bartelmann:1999yn}. Summing the foreground particles $i$ in pixel $p$ gives its dimensionless convergence $\kappa_p$, with
\begin{align}
 W_\kappa(\chi) &= \frac{3\Omega_{\rm m}H_0^2}{2c^2}
       \frac{\chi}{a(\chi)}\left(1-\frac{\chi}{\chi_{\rm src}}\right),
       \label{eq:lc_born}\\
 \kappa_p &= \frac{1}{\bar n\Omega_p}\sum_{i\in p}
       \frac{W_\kappa(\chi_i)}{\chi_i^2}
       -\int_0^{\chi_{\rm src}}W_\kappa(\chi)\,\dd\chi.
\end{align}
Here $a(\chi)$ is the scale factor. The factor $\chi_i^{-2}$ converts the particle count per solid angle into a line-of-sight density contribution, and the integral subtracts the cosmic mean.

\begin{papertable}
\centering\small
\caption{Numerical settings for the continuous light cones and their weak-lensing maps. All lengths are comoving.}
\label{tab:setup_parameters}
\begin{tabularx}{\linewidth}{@{}p{.20\linewidth}Xp{.24\linewidth}@{}}
\toprule
Calculation stage & Parameter & Adopted value\\
\midrule
Initial field & Side length of the parent volume & $16000\,\hmpc$\\
 & Initial particle spacing & $1.953125\,\hmpc$\\
 & Redshift of the initial conditions & 127\\
 & \yuqi{Requested MUSIC region} & \yuqi{$512^3$ cells}\\
 & \yuqi{MUSIC crop on each face} & \yuqi{32 cells}\\
 & \yuqi{Retained core and stride} & \yuqi{$448^3$ cells; 448 cells}\\
 & \yuqi{MUSIC regions per cone} & \yuqi{110}\\
\addlinespace
Emulator and trajectories & Output particle grid per inference tile & $128\times64\times64$\\
 & Input padding on each side of a tile & 48 grid cells\\
 & Available emulator redshift nodes & 61\\
\addlinespace
Light cone and lensing & Sky area of each light cone & $2000\,\mathrm{deg}^2$\\
 & Light-cone redshift range & $0\leq z\leq2.5$\\
 & Number of radial matter shells & 30\\
 & Source redshift for weak lensing & 2.5\\
 & HEALPix resolution of output maps, $N_{\rm side}$ & 2048\\
\bottomrule
\end{tabularx}
\end{papertable}

\section{Numerical setup and samples}
\label{sec:numerical_setup}

Our main sample comprises ten continuous light cones drawn from independent Panphasia realizations. We examine how the initial power on large scales varies with position within each parent volume, then compare the weak-lensing statistics of the cones with those of independent HalfDome maps. Periodically replicated boxes let us test how box size and shell rotations affect the convergence power on large angular scales.

\subsection{Simulation configuration}

Each of the ten independent light cones covers $2000\,\mathrm{deg}^2$ and extends to $z=2.5$ (Table~\ref{tab:setup_parameters}). We adopt the HalfDome matter and baryon density parameters, $\Omega_{\rm m}=0.3089$ and $\Omega_{\rm b}=0.0486$, and the reduced Hubble constant $h=0.6774$, where $H_0=100h\,\mathrm{km\,s^{-1}\,Mpc^{-1}}$. The linear rms density contrast in $8\,\hmpc$ spheres at $z=0$ is $\sigma_8=0.8159$, and the primordial scalar spectral index is $n_s=0.9667$. We use $\Omega_\Lambda=1-\Omega_{\rm m}$ for late-time distances and growth in a flat universe and assume massless neutrinos in the reference spectrum. In this cosmology the cone reaches a comoving distance of $4046\,\hmpc$.

The fine lattice spacing of $1.953125\,\hmpc$ matches the native resolution of the emulator \citep{Jamieson:2024fsp}. \yuqi{Each of the 110 requested MUSIC regions per cone contains $512^3$ fine cells and contributes its central $448^3$ core to the assembled ZA field. The 32-cell crop corresponds to $62.5\,\hmpc$ on each face. The emulator output core spans $128\times64\times64$ cells and uses a 48-cell input halo, read from the assembled field (Fig.~\ref{fig:lc_margins}). The parent volume encloses the cone and all required initial-condition regions.}

We project the particles into 30 shells of equal comoving thickness to obtain radial matter maps. Each particle retains the crossing redshift determined in Section~\ref{sec:lc_crossings}, so particles in the same shell can contribute to the lensing map with different weights.

\subsection{Reference simulations and volume controls}

The ten lensing cones sample independent Panphasia realizations. \yuqi{Spatial variation of the long-wavelength power is assessed with identical translated windows on each coarse parent field.The refined-field power is measured in a fixed window enclosing the lensing region, so its sampling geometry is independent of the partition into supplying cores.}

For an independent test of the evolved, projected matter field, we use ten HalfDome convergence maps at the same source redshift, $z_{\rm src}=2.5$ \citep{Bayer:2024egi}. Averaging the 16 HEALPix child pixels in each output pixel brings these maps from $N_{\rm side}=8192$ to the resolution of our maps, $N_{\rm side}=2048$.

A separate set of periodic boxes lets us vary the simulated volume at fixed particle spacing and emulator resolution. We generate five independent sets of periodic initial conditions with MUSIC for each box length, $250$, $500$, and $1000\,\hmpc$, with $128^3$, $256^3$, and $512^3$ particles, respectively. We use the same redshift-dependent emulator as for the main sample to predict nonlinear particle displacements in these boxes and assess the effects of simulated volume. Shell rotations also change how structures repeat along the line of sight. To test whether rotations improve agreement with the continuous cones, we build two cones per realization, one with a fixed orientation and one with a different orientation in each shell.

\section{Initial-field and numerical validation}
\label{sec:analysis}

\subsection{Spatial sampling of the initial power spectrum}

The initial power spectra show substantial scatter at the longest wavelengths sampled by our light cones. To assess whether this scatter is consistent with cosmic variance, we compare identical spatial windows at different positions within each parent field. We use MUSIC to compute each parent field on a separate $128^3$ grid spanning the full $16000\,\hmpc$ cube, allowing this comparison without repeating the local refinement.

Our reference window (R0) covers the initial conditions of the lensing cone. Shifting it by zero or half a box length along each axis gives eight disjoint windows (R0--R7) with identical shape, orientation and taper.

\begin{widefigure}
\begin{minipage}[t]{.48\linewidth}\vspace{0pt}\centering
 \includegraphics[width=\linewidth]{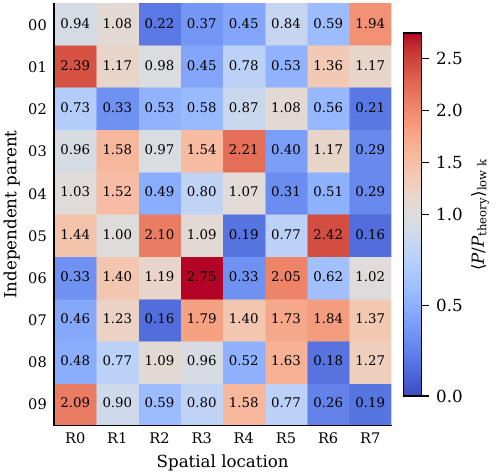}
 \caption{Long-wavelength power in eight windows. Rows correspond to independent parent fields and columns to window positions. Each cell gives the mean $P/P_{\rm theory}$ over six bins with $k<0.0012\,h\,\mathrm{Mpc}^{-1}$.}
 \label{fig:validation_parent_windows}
\end{minipage}\hfill
\begin{minipage}[t]{.48\linewidth}\vspace{0pt}\centering
 \includegraphics[width=\linewidth]{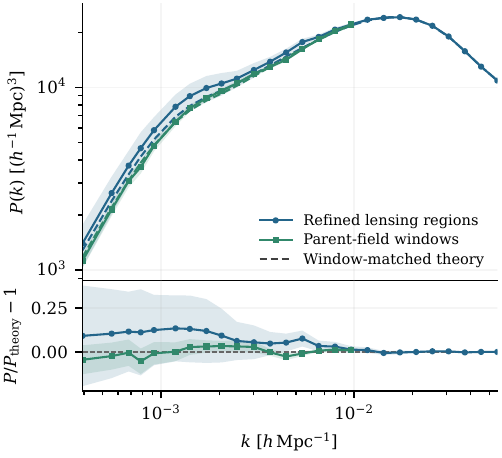}
 \caption{Mean initial power in the refined lensing regions (blue) and the eight windows per coarse parent grid (green). Dashed curves show the matched linear predictions. Shading gives one standard error across ten parent fields.}
 \label{fig:validation_ic}
\end{minipage}
\end{widefigure}

Figure~\ref{fig:validation_parent_windows} shows the ratio of measured power $P(k)$ to the linear prediction $P_{\rm theory}(k)$ averaged over the six lowest bins. We match each prediction to the spatial window, grid response and weighted-mean subtraction. Even within parent field 6, the ratio ranges from $0.33$ in R4 to $2.75$ in R3. Across all windows it spans $0.16$--$2.75$. The windows share long-wavelength modes, so we average them within each parent first. The ten independent means give $0.977\pm0.070$.

Figure~\ref{fig:validation_ic} compares our lensing sample with this spatial average as a function of $k$. The green curve averages the eight window spectra within each parent and then over the ten parents. The blue curve averages one refined spectrum per parent at the location of R0. We infer the density contrast in each refined region from the ZA displacement extrapolated to $z=0$,

\begin{equation}
 \delta_{\rm ZA}(\bm q)=-\nabla_{\Delta q}\cdot\bm\Psi_{\rm ZA,0}(\bm q),
\end{equation}
where the divergence uses centred differences at spacing $\Delta q$. The lower panel shows $P/P_{\rm theory}-1$ for each measurement.

For the refined regions, we average $P/P_{\rm theory}$ over the five bins with $k<0.001\,h\,\mathrm{Mpc}^{-1}$. Across ten realizations the mean is $1.110$ at the lensing locations. 

The lensing mean is consistent with unity, with a broad 95\% Student-$t$ confidence interval of $[0.571,1.649]]$. At shorter wavelengths the mean ratio lies within one standard error of unity in all bins spanning $0.01<k<0.06\,h\,\mathrm{Mpc}^{-1}$.

\subsection{Boundary and trajectory consistency}

\begin{papertable}
\small
\caption{\yuqi{IC boundary consistency and cost for crops of a $512^3$ MUSIC region. Values are means $\pm$ standard errors across ten independent parent fields. Costs include full-field output and ZA extraction with four MUSIC threads, normalized by the supplying core volume.}}
\label{tab:ic_buffer_choice}
\begin{tabular}{@{}cccc@{}}
\toprule
\shortstack{Crop per face\\(cells)} & Supplying core & \shortstack{Overlap RMS\\difference (\%)} & \shortstack{Estimated IC cost\\per $(h^{-1}\mathrm{Gpc})^3$ (core-hours)}\\
\midrule
16 & $480^3$ & $0.570 \pm 0.015$ & $0.53 \pm 0.01$\\
32 & $448^3$ & $0.493 \pm 0.011$ & $0.65 \pm 0.01$\\
64 & $384^3$ & $0.424 \pm 0.019$ & $1.05 \pm 0.01$\\
128 & $256^3$ & $0.328 \pm 0.023$ & $3.55 \pm 0.05$\\
\bottomrule
\end{tabular}
\end{papertable}

\begin{widefigure}
 \centering
 \includegraphics[width=.52\linewidth]{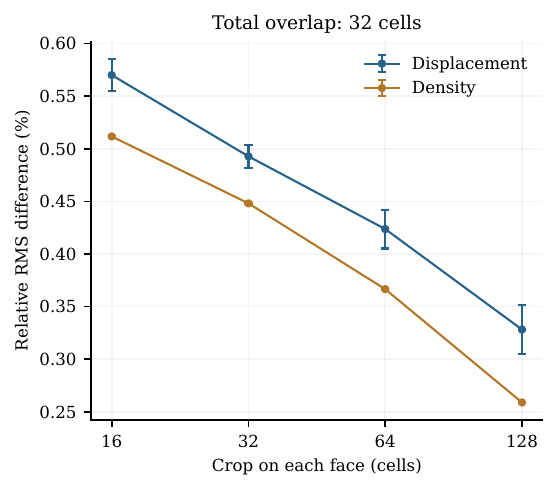}
 \caption{\yuqi{Boundary differences after discarding 16, 32, 64 or 128 cells from each face of a requested MUSIC region (horizontal axis). For each crop, the separation between neighbouring regions is chosen so that their retained volumes share an overlap of 32 cells in total along the separation axis. This fixed validation width is independent of the crop and does not reduce the supplying core.}}
 \label{fig:validation_numerics}
\end{widefigure}

\begin{widefigure}
 \centering
 \includegraphics[width=.85\linewidth,height=.55\textheight,keepaspectratio]{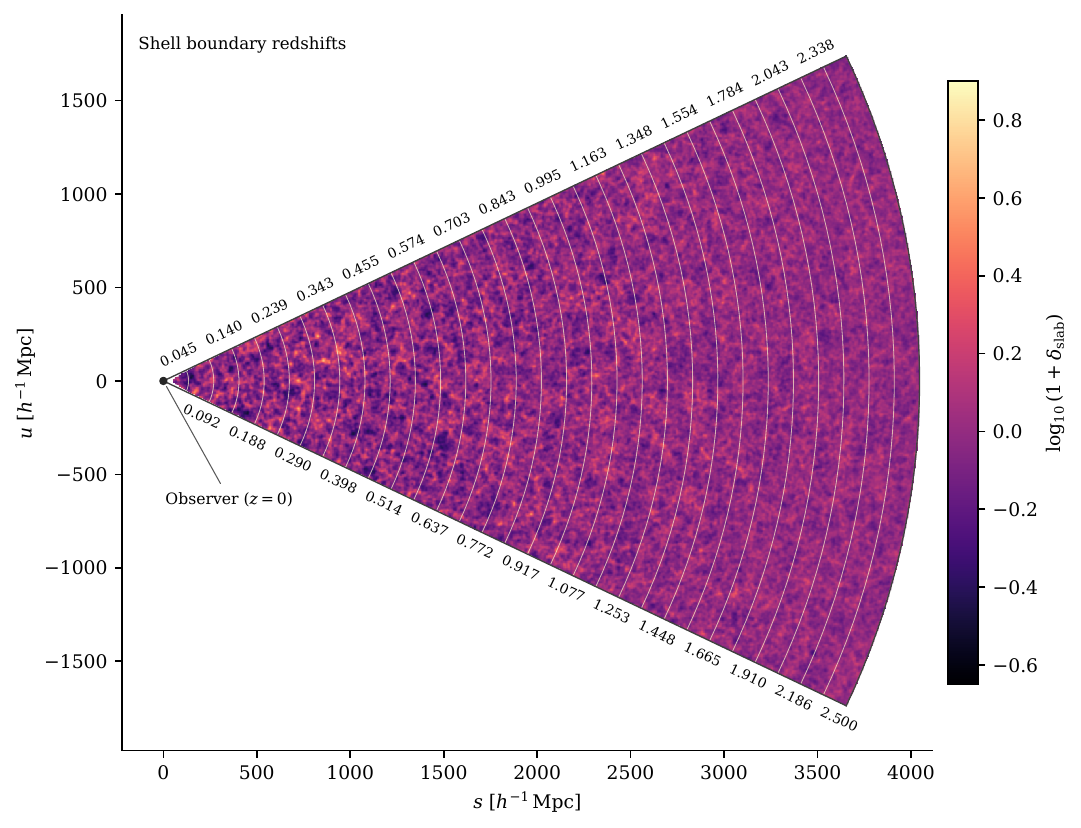}
 \caption{Matter density in a comoving slice of thickness $60\,\hmpc$ through one continuous light cone. Arcs mark the 30 shell boundaries, with their redshifts labelled along the edges.}
 \label{fig:lc_continuity}
\end{widefigure}

\yuqi{In practice, we crop 32 cells from each face of each requested MUSIC region. To assess this choice, we compare crops of 16, 32, 64 and 128 cells per face using identical $32\times256\times256$-cell overlaps (Table~\ref{tab:ic_buffer_choice}; Fig.~\ref{fig:validation_numerics}). The 32-cell crop gives mean relative RMS differences of $(0.493\pm0.011)\%$ for displacement and $(0.4481\pm0.0003)\%$ for linear density. Increasing the crop to 64 cells reduces the displacement difference to $(0.424\pm0.019)\%$, but shrinks the supplying core from $448^3$ to $384^3$ and increases the IC cost per unit volume. We therefore adopt 32 cells per face as a balance between computational efficiency and boundary consistency. The validation overlap is used only to compare local solutions and is not subtracted again from the production core.}

With a sampled realization, we test trajectory interpolation against direct emulator predictions at the midpoints of four intervals. In each interval, the 99th percentile of the displacement difference is below $0.00680\,\hmpc$. To measure the effect of time sampling on the light-cone crossings themselves, we repeat the crossing calculation for the full cone using every other trajectory node, reducing the number of intervals from 60 to 30. For particles with a crossing on both grids before angular selection, the RMS shift in crossing position is $0.00204\,\hmpc$, about $0.1\%$ of the initial particle spacing. For this $1.81\times10^9$-particle cone, 1,296 particles pass the final selection on only one of the two grids.
\section{Continuous light cones and statistical validation}
\label{sec:result}

\begin{widefigure}
 \centering
 \includegraphics[width=\linewidth,height=.60\textheight,keepaspectratio]{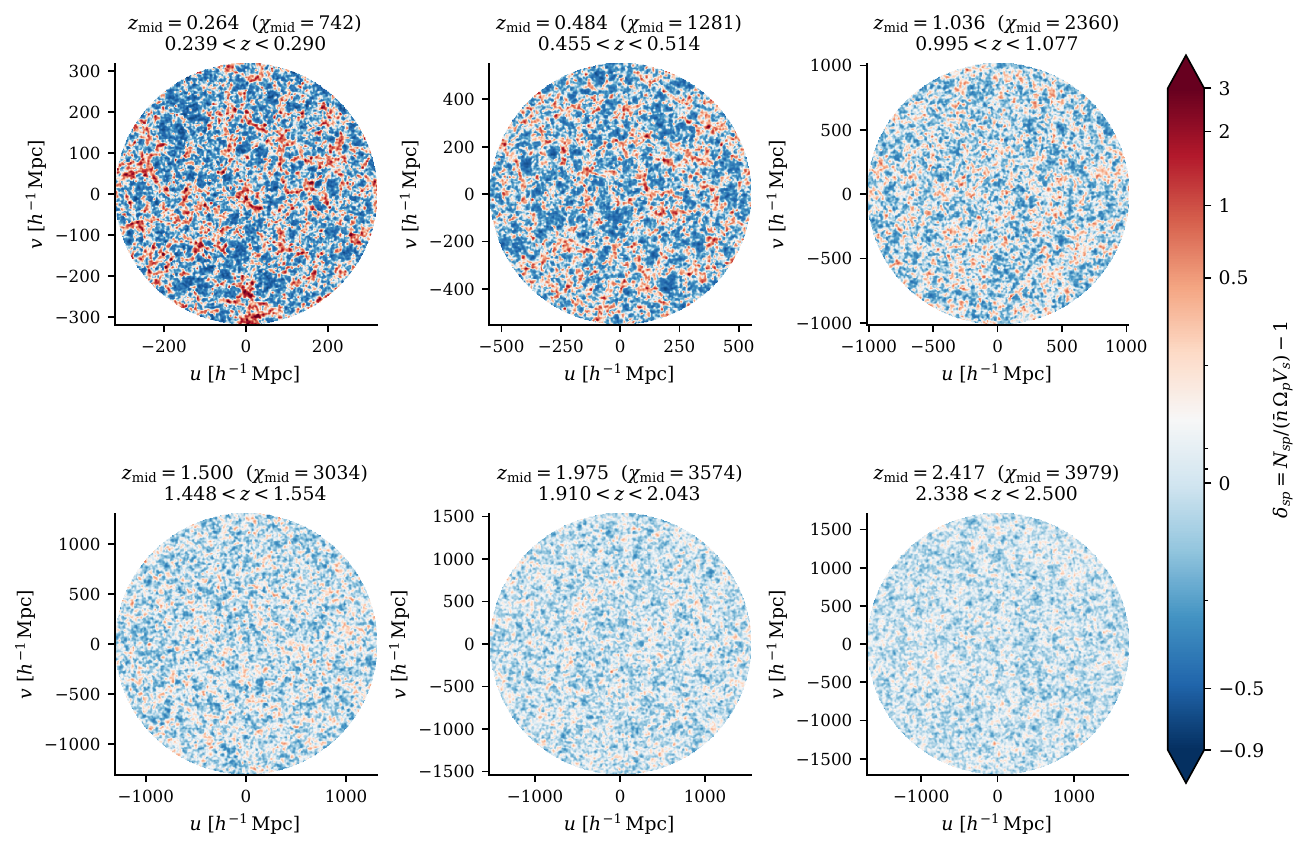}
 \caption{Projected matter overdensity in six shells of one light cone. In each panel, $\chi_{\rm mid}$ is the comoving distance from the observer to the shell midpoint in $\hmpc$, and $z_{\rm mid}$ is the corresponding redshift. All maps use the same colour scale and a Gaussian beam of $20'$ FWHM.}
 \label{fig:lc_six_slices}
\end{widefigure}

\subsection{Structure of the continuous light cone}

Figure~\ref{fig:lc_continuity} shows the matter distribution in a slice extending from the observer to $z=2.5$. With the observer at the origin, $s$ and $u$ are the comoving coordinates parallel and perpendicular to the cone axis, respectively. To measure the overdensity $\delta_{\rm slab}$ in the slice, we smooth the measured particle counts and the counts expected at the cosmic mean density with the same kernel. Their ratio in each cell gives $1+\delta_{\rm slab}$. On the logarithmic colour scale, $\log_{10}(1+\delta_{\rm slab})$, positive values mark overdense regions and negative values mark underdense regions.

Figure~\ref{fig:lc_six_slices} shows the projected matter overdensity $\delta_{sp}$ (Eq.~\ref{eq:lc_shell}) in six radial shells of the same light cone. Each panel is labelled with the comoving distance to the shell midpoint, $\chi_{\rm mid}$, and the corresponding redshift, $z_{\rm mid}=z(\chi_{\rm mid})$. We use this distance to convert angular positions into transverse comoving coordinates $u$ and $v$ along two fixed, orthogonal axes in the plane of the sky. Since all six maps cover the same patch of sky, the more distant shells span a larger transverse comoving area.

\begin{widefigure}
 \centering
 \includegraphics[width=\linewidth]{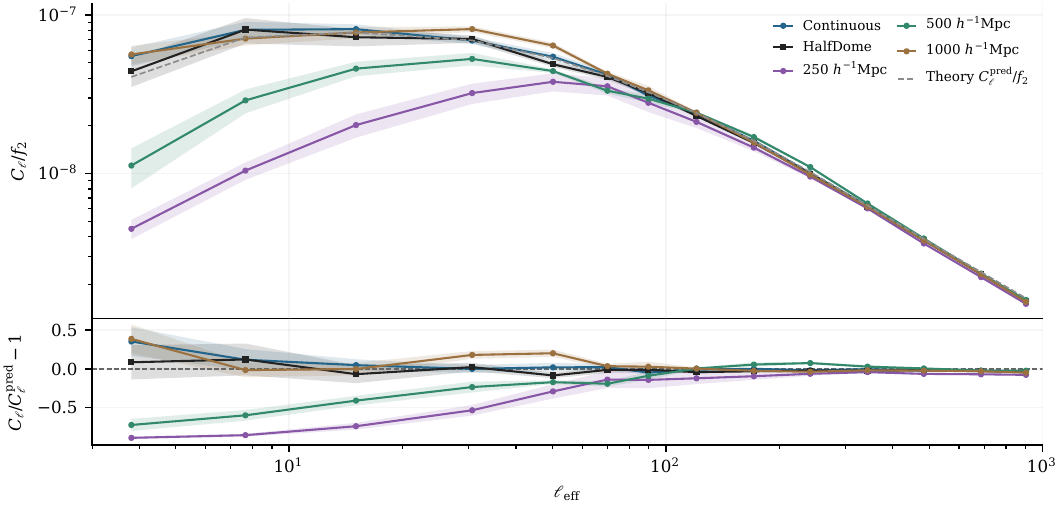}
 \caption{Mean convergence power at $z_{\rm src}=2.5$. Blue circles and black squares show the means of ten continuous cones and ten HalfDome maps. Purple, green and brown circles show periodic boxes result with fixed orientations and side lengths with $250$, $500$ and $1000\,\hmpc$, each averaged over five realizations. The upper panel compares $C_\ell/f_2$ with the prediction for the same sky window, $C_\ell^{\rm pred}/f_2$ (grey dashed curve). The lower panel shows $C_\ell/C_\ell^{\rm pred}-1$. Shaded bands indicate one standard error of the mean. The continuous and HalfDome spectra agree to within $3.4\%$ for $100\leq\ell_{\rm eff}\leq1000$. Relative to the prediction, the two smaller boxes show a deficit at low multipoles, while the $1000\,\hmpc$ boxes show an excess around $\ell_{\rm eff}\simeq30$--$50$.}
 \label{fig:validation_angular}
\end{widefigure}

\subsection{Convergence angular power spectra}

Figure~\ref{fig:validation_angular} compares the convergence power spectra for sources at $z_{\rm src}=2.5$. The continuous cones closely follow HalfDome, with both spectra reaching a broad maximum at $\ell_{\rm eff}\simeq8$--$15$ before declining towards higher multipoles. The $250$ and $500\,\hmpc$ boxes have less power at low multipoles, shifting their maxima to $\ell_{\rm eff}\simeq50$ and $31$, respectively. This suppression highlights the importance of retaining long-wavelength modes to recover the large-angle lensing signal.

We measure the power spectrum of each convergence map within the same sky cap, using only fully covered pixels. The angular window $w(\hat{\bm n})$ is unity in the interior of the cap, tapers to zero across its outermost $2^\circ$ with a half-cosine profile, and vanishes outside. For each sky direction $\hat{\bm n}$, the windowed convergence is
\begin{equation}
 \begin{aligned}
  \kappa^w(\hat{\bm n}) &= w(\hat{\bm n})[\kappa(\hat{\bm n})-\bar\kappa_w],\\
  \bar\kappa_w &= \frac{\int w\kappa\,\dd\Omega}{\int w\,\dd\Omega},
 \end{aligned}
\end{equation}
where $\bar\kappa_w$ is the weighted mean convergence and $\dd\Omega$ is the solid-angle element. The finite window couples angular modes. We therefore characterize each map by its pseudo-spectrum \citep{Hivon:2001jp},
\begin{equation}
 \widetilde C_\ell=\frac{1}{2\ell+1}\sum_{m=-\ell}^{\ell}|a_{\ell m}[\kappa^w]|^2,
\end{equation}
where $a_{\ell m}[\kappa^w]$ is the spherical harmonic coefficient of the windowed map at multipole $\ell$ and order $m$. We retain the contribution from particle discreteness because particles displaced from a lattice need not follow Poisson statistics.

For each sample, we average the individual map spectra and then bin the multipoles with weights $2\ell+1$. In Figs.~\ref{fig:validation_angular} and \ref{fig:validation_smallbox_power}, $C_\ell$ denotes the resulting mean bandpower. Each bin is plotted at its effective multipole $\ell_{\rm eff}$, the mean of the multipoles in that bin with the same weights.

On large angular scales, the comparison with HalfDome is limited by sampling variance. The $24.7\%$ excess in the lowest band, $2\leq\ell\leq5$, amounts to only $0.93\sigma$, and all differences below $\ell_{\rm eff}=100$ remain within $1.6\sigma$. Here $\sigma$ is the uncertainty on the difference between the two independent means, obtained by adding their standard errors in quadrature. The large fractional offset in the lowest band therefore remains consistent with sampling fluctuations.

At smaller angular scales, the spectra agree at the few-percent level. Over $100\leq\ell_{\rm eff}\leq1000$, the continuous mean stays within $3.4\%$ of HalfDome in every band, tightening to $1.1\%$ in the three highest bands. The sampling errors also decrease on these scales, so some of these small offsets exceed the combined standard error, with the largest reaching $2.38\sigma$.

To compare theory with the measured power, we first multiply the full-sky convergence spectrum $C_{\ell'}^{\kappa,\rm th}$ by $p_{\ell'}^2$, where $p_{\ell'}$ is the HEALPix pixel window. We use a continuous axisymmetric cap to model how the angular window and the subtraction of the weighted mean affect this spectrum. Averaging the result over the same multipole bins as the data gives the predicted bandpower $C_\ell^{\rm pred}$. In the upper panel of Fig.~\ref{fig:validation_angular}, we divide both the measured and predicted power by $f_2=(4\pi)^{-1}\int_{S^2}w^2\,\dd\Omega$, the full-sky mean of the squared angular weight. This factor cancels in the fractional difference $C_\ell/C_\ell^{\rm pred}-1$ shown in the lower panel.

The full-sky convergence spectrum $C_\ell^{\kappa,\rm th}$ follows from projecting the matter power spectrum with the lensing kernel $W_\kappa$ in Eq.~\ref{eq:lc_born}. We compute the linear spectrum $P_{\rm lin}(k,z)$ with CLASS \citep{Blas:2011rf} and the nonlinear spectrum $P_{\rm NL}(k,z)$ with the Halofit prescription of Takahashi et al.~\cite{Takahashi:2012em}. For $\ell>64$, we use the Limber projection $C_\ell^{\rm Limber}$ for the full nonlinear power. At lower multipoles, where this approximation is less accurate \citep{LoVerde:2008re}, we use the spherical projection $C_\ell^{\rm sph}$ for the linear power and apply Limber only to the nonlinear correction $\Delta P=P_{\rm NL}-P_{\rm lin}$. This gives
\begin{equation}
 C_\ell^{\kappa,\rm th}=
 \left\{\begin{array}{@{}l@{\enspace}l@{}}
 C_\ell^{\rm sph}[P_{\rm lin}]+C_\ell^{\rm Limber}[\Delta P], & 1\leq\ell\leq64,\\
 C_\ell^{\rm Limber}[P_{\rm NL}], & \ell>64.
 \end{array}\right.
\end{equation}
The linear spherical projection integrates over comoving wavenumber $k$ with a radial kernel $I_\ell^\kappa(k)$,
\begin{equation}
 \begin{aligned}
  I_\ell^\kappa(k)&=\int_0^{\chi_{\rm src}}\dd\chi\,
       W_\kappa(\chi)D(z(\chi))j_\ell(k\chi),\\
  C_\ell^{\rm sph}[P_{\rm lin}]&=\frac{2}{\pi}\int k^2\dd k\,
       P_{\rm lin}(k,0)[I_\ell^\kappa(k)]^2,
 \end{aligned}
\end{equation}
where $\chi_{\rm src}$ is the comoving distance to the source plane, $D(z)$ is the linear growth factor with $D(0)=1$, and $j_\ell$ is the spherical Bessel function of order $\ell$.

The continuous-cone spectrum follows the window-matched prediction to within $5\%$ over $20\leq\ell_{\rm eff}\leq1000$ (Fig.~\ref{fig:validation_angular}). The largest departure occurs in the lowest band, where the excess of $(35.3\pm18.5)\%$ is accompanied by substantial scatter among realizations, limiting the precision of the comparison on these scales. At the highest multipoles, both the continuous and HalfDome spectra show a slight downturn relative to the prediction, reaching deficits of $3.2\%$ and $4.2\%$, respectively, in the last band.

\begin{widefigure}
 \centering
 \includegraphics[width=\linewidth,height=.66\textheight,keepaspectratio]{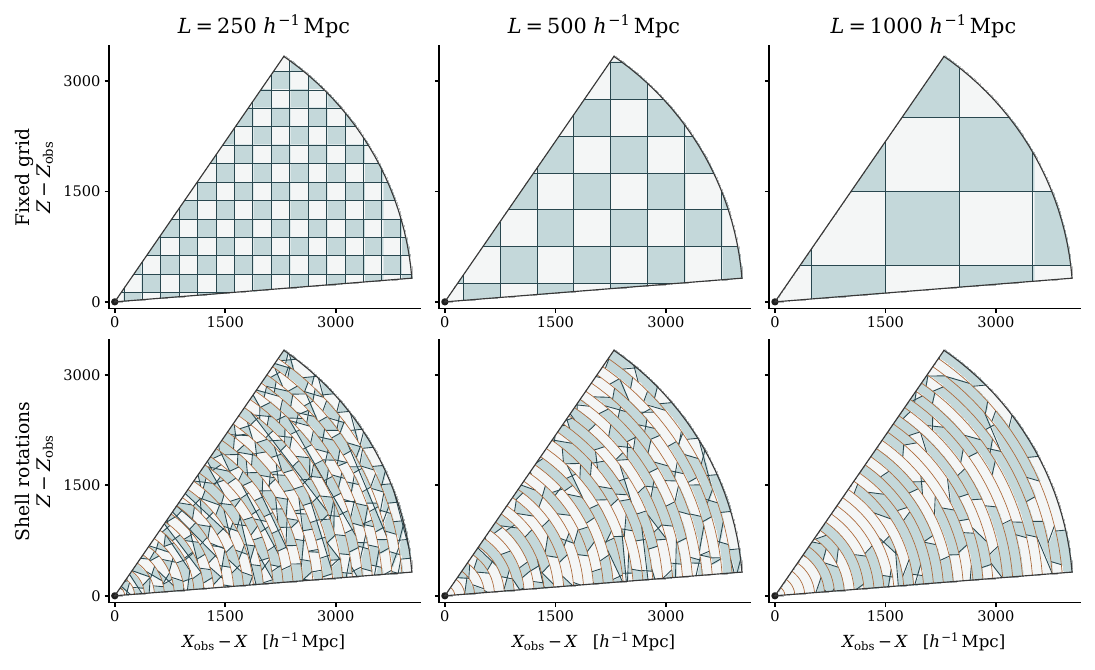}
 \caption{Periodically replicated boxes in a slice through the observer. The lattice orientation is fixed in the top row and varies from shell to shell in the bottom row. Dark lines mark box boundaries.}
 \label{fig:lc_boxes_scale}
\end{widefigure}

\subsection{Continuous versus periodically replicated light cones}

Replicating a periodic box along the line of sight repeats the structures it contains. One method is to rotate the box from one radial shell to the next , but the longest wavelength in the underlying density field is still set by the comoving box size $L$. Figure~\ref{fig:lc_boxes_scale} shows both constructions in the plane $Y=Y_{\rm obs}$. The coordinates $X_{\rm obs}-X$ and $Z-Z_{\rm obs}$ give comoving offsets from the observer at the centre of the reference box.

Figure~\ref{fig:validation_smallbox_power} isolates the effect of box size by comparing each mean spectrum directly with the continuous mean. In the lowest band, $2\leq\ell\leq5$, the fixed $250$ and $500\,\hmpc$ boxes retain only $8\%$ and $20\%$ of the continuous power. By $\ell_{\rm eff}\simeq90$ these fractions reach $90\%$ and $96\%$. The fixed $1000\,\hmpc$ boxes give $102\%$ in the lowest band, with substantial scatter among realizations. Around $\ell_{\rm eff}\simeq30$--$50$, their mean power rises to about $18\%$ above the continuous mean.

Rotating successive shells raises the lowest-band fractions to $18\%$ and $56\%$ for the two smaller boxes, but lowers the fraction to $62\%$ for the largest box. For the $1000\,\hmpc$ boxes, rotation also turns the excess around $\ell_{\rm eff}\simeq30$--$50$ into a deficit of $12$--$17\%$. The agreement therefore depends on both angular scale and shell orientation. Rotations change how structures in different shells line up on the sky while leaving the longest available wavelength fixed at $L$.

At $100\leq\ell_{\rm eff}\leq1000$, the fixed $250\,\hmpc$ boxes still fall $3.9$--$11.3\%$ below the continuous mean. The fixed $500\,\hmpc$ boxes now exceed it by $0.3$--$9.5\%$, whereas the fixed $1000\,\hmpc$ boxes stay within $2.6\%$ in every band.

\begin{columnfigure}
 \centering
 \includegraphics[width=.78\linewidth]{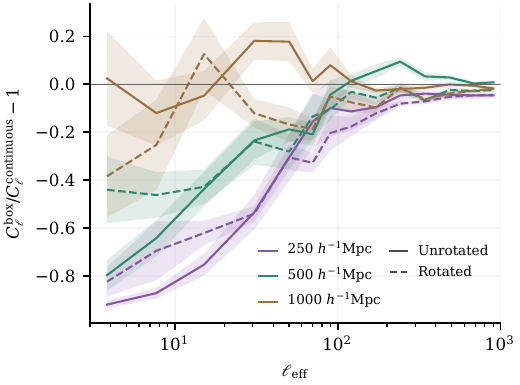}
 \caption{Mean convergence power in periodic boxes relative to the continuous cones. Purple, green and brown show box lengths of $250$, $500$ and $1000\,\hmpc$, respectively. Solid curves keep the box orientation fixed and dashed curves rotate it between shells. The horizontal line marks equal power. Shading gives one standard error propagated from both means. The two smaller boxes show a deficit in every band below $\ell_{\rm eff}=100$ with and without shell rotations.}
 \label{fig:validation_smallbox_power}
\end{columnfigure}

\subsection{Non-Gaussian convergence statistics}

\begin{widefigure}
 \includegraphics[width=\linewidth]{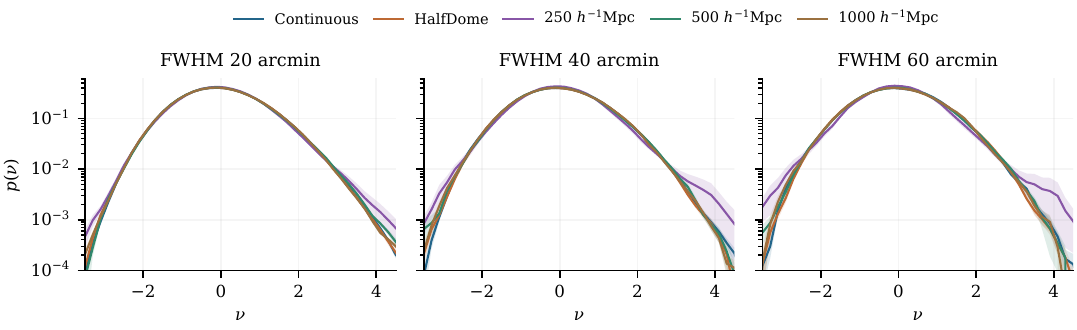}
 \caption{One-point probability density of the standardized convergence $\nu$ for Gaussian beams with FWHM of $20'$, $40'$ and $60'$ (left to right). Blue and orange show the continuous and HalfDome maps. Purple, green and brown show fixed orientation boxes of side $250$, $500$ and $1000\,\hmpc$, respectively. Shading gives one standard error of the mean. The distributions nearly coincide around $\nu=0$. At $40'$ and $60'$ the $250\,\hmpc$ boxes show a more extended positive tail and larger scatter.}
 \label{fig:validation_pdf_peaks}
\end{widefigure}

\begin{widefigure}
 \includegraphics[width=\linewidth]{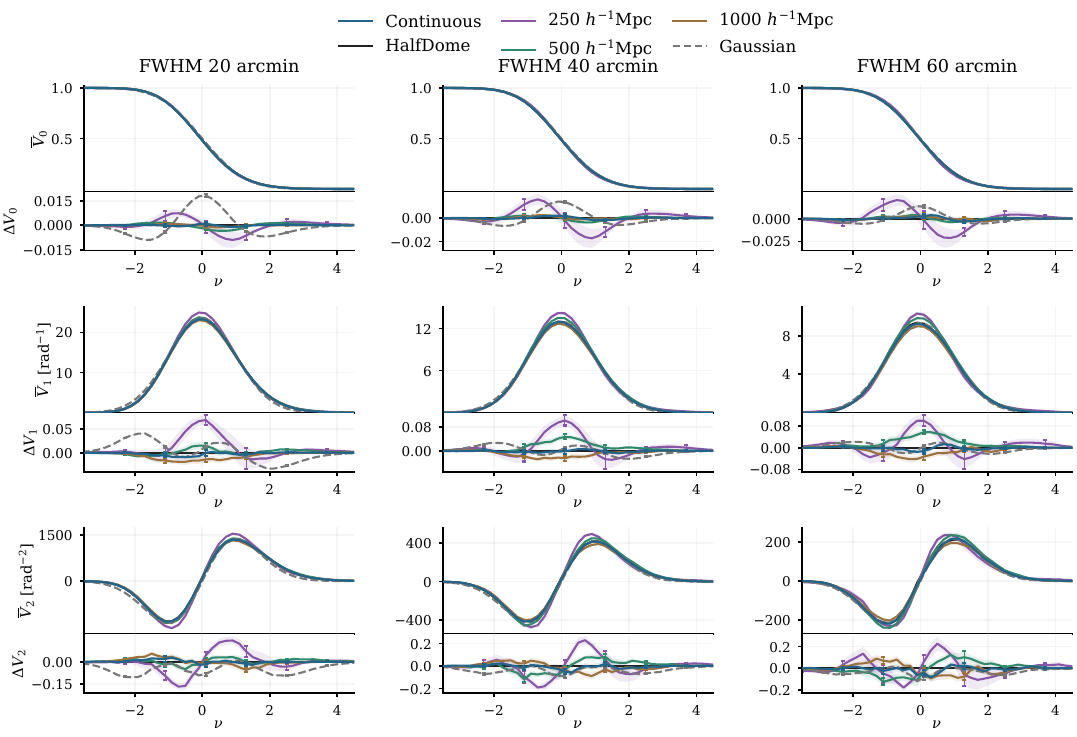}
 \caption{Minkowski functionals for the continuous cones (blue), HalfDome (black) and unrotated boxes of side $250$, $500$ and $1000\,\hmpc$. Each rows showing area fraction, contour length and contour curvature, while each columns show $20'$, $40'$ and $60'$ smoothing. Upper panels show ensemble means $\overline V_j$ with standard errors. Lower panels show the normalized differences $\Delta V_j$ of Eq.~\ref{eq:lc_mf_hd_residual} with bootstrap errors. Dashed curves show Gaussian predictions based on the HalfDome field and gradient variances.}
 \label{fig:validation_mfs}
\end{widefigure}

To compare the maps beyond their power spectra, we examine how often a given convergence occurs and how regions above a given threshold are shaped. We use multipoles $20\leq\ell<1000$ and smooth each map with Gaussian beams of full width at half maximum (FWHM) $20'$, $40'$ and $60'$. At each scale we use only pixels at least $5^\circ$ inside the cap boundary. The standardized convergence $\nu$ is the deviation of the smoothed convergence from its mean in this region, in units of its standard deviation there.

The continuous cones reproduce the overall shape of the HalfDome one-point distribution across the three smoothing scales, with particularly close agreement near the centre (Fig.~\ref{fig:validation_pdf_peaks}). The clearest dependence on box size appears in the positive tail, where the $250\,\hmpc$ boxes have a higher probability density at $40'$ and $60'$ smoothing. Since each map is standardized to zero mean and unit variance, this difference reflects the shape of the distribution beyond its first two moments.

The enhanced positive tail in the smallest boxes may reflect both periodic repetition and the normalization used to define $\nu$. Repeated structures along the line of sight can alter the abundance and alignment of high-convergence features. At $60'$ smoothing, the mean fraction of pixels with $3\leq\nu<4$ is $(0.51\pm0.27)\%$ for the $250\,\hmpc$ boxes, compared with about $0.2$--$0.3\%$ for the other samples, with substantial scatter among the five realizations.

The first Minkowski functional, $V_0(\nu)$, gives the fraction of the analysis area $A$ above threshold $\nu$, which is also the probability that a pixel exceeds that threshold. The other two functionals describe the boundaries of these regions. $V_1$ is their total contour length divided by $4A$, in $\mathrm{rad}^{-1}$, and $V_2$ is their integrated geodesic curvature divided by $2\pi A$, in $\mathrm{rad}^{-2}$ \citep{Schmalzing:1997uc}.

Figure~\ref{fig:validation_mfs} compares each ensemble mean $\overline V_j$ with the HalfDome mean $\overline V_j^{\rm HD}$. To keep the comparison well defined where a reference curve crosses zero, we normalize the difference at each smoothing scale by the largest absolute HalfDome mean over all measured thresholds $\nu'$,
\begin{equation}
 \Delta V_j(\nu)=
 \frac{\overline{V}_j(\nu)-\overline{V}_j^{\rm HD}(\nu)}
 {\max_{\nu'}|\overline{V}_j^{\rm HD}(\nu')|}.
 \label{eq:lc_mf_hd_residual}
\end{equation}
We estimate the uncertainty at each threshold from 5000 bootstrap resamples of the maps, recomputing the HalfDome mean and the normalization in each resample.

The continuous cones reproduce the HalfDome Minkowski functionals more closely overall than the periodically replicated $250$ and $500\,\hmpc$ boxes, particularly in contour length and curvature. The continuous and HalfDome maps give similar area fractions and contour lengths. Across all thresholds and smoothing scales shown, $|\Delta V_0|<0.004$ and $|\Delta V_1|<0.015$. 

\subsection{Computational performance}

For a light cone containing $1.81\times10^9$ particles, we estimate a total cost of \yuqi{68} CPU core-hours and \yuqi{3} GPU hours (Table~\ref{tab:lc_runtime}). Generating the initial conditions with MUSIC accounts for \yuqi{64.5} of those core-hours. Once the initial displacements are cached, constructing the cone again from the same realization takes an estimated \yuqi{3} CPU core-hours and \yuqi{3} GPU hours. These estimates cover all production stages from initial conditions through writing the particles to disk. They exclude model training, initialization and compilation, separate validation runs, map projection and statistical analysis.

We scale the HalfDome FastPM timings for initial-condition generation and particle-mesh evolution linearly to the particle count of our cone \citep[Table~2]{Bayer:2024egi}. The resulting estimate of 1889 CPU core-hours is about \yuqi{28} times the CPU cost of constructing a cone on our hardware.

\begin{table}[!tbp]
\centering\small
\caption{Estimated cost for one $2000\,\mathrm{deg}^2$ cone containing $1.81\times10^9$ particles. Initial-condition timings cover the full cone. Construction costs are estimated from 40 tiles. CPU hours are core-hours on Intel Xeon Gold 6342 processors. GPU hours include inference and data transfers on an NVIDIA RTX 4090.}
\label{tab:lc_runtime}
\begin{tabular}{@{}p{.53\columnwidth}r@{\hspace{.8em}}r@{}}
\toprule
Calculation stage & CPU hours & GPU hours\\
\midrule
\multicolumn{3}{@{}l}{\textbf{Initial conditions}}\\
Initial-condition generation with MUSIC &  \yuqi{64.5} & ---\\
IC preparation and ZA caching &  \yuqi{$0.88$} & ---\\
\midrule
\multicolumn{3}{@{}l}{\textbf{Light-cone construction}}\\
Emulator input assembly &  \yuqi{1.82} & ---\\
Nonlinear displacement inference & --- & $\simeq\,\yuqi{3}$\\
Trajectory intersections &  \yuqi{0.65} & ---\\
Writing light-cone particles to disk & 0.42 & ---\\
\midrule
Total & $\simeq\,\yuqi{68}$ & $\simeq\,\yuqi{3}$\\
\bottomrule
\end{tabular}
\end{table}
\section{Summary and discussion}
\label{sec:conclusion}

We constructed ten independent matter light cones, each covering $2000\,\mathrm{deg}^2$ from the observer to $z=2.5$. All regions of a cone draw their initial displacements from the same parent field. Its size sets the longest wavelengths they share, while the survey geometry determines where nonlinear displacement predictions are needed. Following the same particles across epochs allows us to interpolate their trajectories and locate their individual light-cone crossings. We evaluate the lensing weight at each particle's crossing distance, retaining the redshift variation within each radial shell.

\yuqi{For a crop of 32 cells per face, neighbouring MUSIC regions have a mean relative RMS displacement difference of $(0.493\pm0.011)\%$ in overlaps with a total width of 32 cells.} With the initial field held fixed, shifting an emulator tile in the reference realization gave identical nonlinear displacements for the overlapping particles at all three redshifts tested. Reducing the number of trajectory intervals from 60 to 30 shifted the crossing positions by an RMS distance of $0.00204\,\hmpc$ for particles with crossings on both grids before angular selection. This is about $0.1\%$ of the initial particle spacing.

On the longest wavelengths measured, the mean initial power in the lensing regions is consistent with linear theory. For $k<0.001\,h\,\mathrm{Mpc}^{-1}$, the mean ratio of measured power to the window-matched prediction is $\yuqi{1.110}$, with a 95\% confidence interval of $[\yuqi{0.571},\yuqi{1.649}]$. The amplitude on these scales is therefore weakly constrained by the ten cones, and measurements at different locations within the same parent field show substantial variation.

For sources at $z_{\rm src}=2.5$, the clearest difference between the continuous cones and the two smallest periodically replicated boxes appears at large angular scales. In the lowest band, $2\leq\ell\leq5$, the unrotated $250$ and $500\,\hmpc$ boxes retain only $8\%$ and $\yuqi{20}\%$ of the continuous mean convergence power, respectively. The continuous mean is $\yuqi{24.7}\%$ above the independent HalfDome mean in this band, a difference of $\yuqi{0.93}$ combined standard errors. Over $100\leq\ell_{\rm eff}\leq1000$, the continuous mean is within $3.4\%$ of the HalfDome mean in every band.

After smoothing, the continuous and HalfDome maps have similar one-point convergence distributions near the mean. \yuqi{The Minkowski functionals show closer overall agreement with HalfDome than those of the periodically replicated $250$ and $500\,\hmpc$ boxes, particularly in contour length and curvature.}

Constructing a cone of $1.81\times10^9$ particles costs an estimated \yuqi{68 CPU core-hours (about $1/28$ of the particle-count-scaled HalfDome CPU benchmark) plus 3 GPU hours}, with initial-condition generation accounting for most of the CPU cost. Reusing the initial displacements for the same realization reduces the estimate to \yuqi{3} CPU core-hours and \yuqi{3} GPU hours. Once the cone is built, we can apply different radial selections directly to the recorded particle crossing redshifts.

\begin{acknowledgments}
This work is supported by the National Natural Science Foundation
of China Grant No. 12625302.
\end{acknowledgments}

\bibliographystyle{jsty3-author}
\bibliography{references}

@article{DESI:2016fyo,
    author = "Aghamousa, Amir and others",
    collaboration = "DESI",
    title = "{The DESI Experiment Part I: Science,Targeting, and Survey Design}",
    eprint = "1611.00036",
    archivePrefix = "arXiv",
    primaryClass = "astro-ph.IM",
    reportNumber = "FERMILAB-PUB-16-517-AE",
    month = "10",
    year = "2016"
}

@article{Euclid:2024yrr,
    author = "Mellier, Y. and others",
    collaboration = "Euclid",
    title = "{Euclid - I. Overview of the Euclid mission}",
    eprint = "2405.13491",
    archivePrefix = "arXiv",
    primaryClass = "astro-ph.CO",
    doi = "10.1051/0004-6361/202450810",
    journal = "Astron. Astrophys.",
    volume = "697",
    pages = "A1",
    year = "2025"
}

@article{LSST:2008ijt,
    author = "Ivezi{\'c}, {\v{Z}}eljko and others",
    collaboration = "LSST",
    title = "{LSST: from Science Drivers to Reference Design and Anticipated Data Products}",
    eprint = "0805.2366",
    archivePrefix = "arXiv",
    primaryClass = "astro-ph",
    reportNumber = "SLAC-PUB-16076",
    doi = "10.3847/1538-4357/ab042c",
    journal = "Astrophys. J.",
    volume = "873",
    number = "2",
    pages = "111",
    year = "2019"
}

@article{Croton:2005hbr,
    author = "Croton, Darren J. and Springel, Volker and White, Simon D. M. and De Lucia, G. and Frenk, C. S. and Gao, L. and Jenkins, A. and Kauffmann, G. and Navarro, J. F. and Yoshida, N.",
    title = "{The Many lives of AGN: Cooling flows, black holes and the luminosities and colours of galaxies}",
    eprint = "astro-ph/0602065",
    archivePrefix = "arXiv",
    doi = "10.1111/j.1365-2966.2006.09994.x",
    journal = "Mon. Not. Roy. Astron. Soc.",
    volume = "365",
    pages = "11--28",
    year = "2006",
    note = "[Erratum: Mon.Not.Roy.Astron.Soc. 367, 864 (2006)]"
}

@article{Springel:2017tpz,
    author = "Springel, Volker and others",
    title = "{First results from the IllustrisTNG simulations: matter and galaxy clustering}",
    eprint = "1707.03397",
    archivePrefix = "arXiv",
    primaryClass = "astro-ph.GA",
    doi = "10.1093/mnras/stx3304",
    journal = "Mon. Not. Roy. Astron. Soc.",
    volume = "475",
    number = "1",
    pages = "676--698",
    year = "2018"
}

@article{Maksimova:2021ynf,
    author = "Maksimova, Nina A. and Garrison, Lehman H. and Eisenstein, Daniel J. and Hadzhiyska, Boryana and Bose, Sownak and Satterthwaite, Thomas P.",
    title = "{AbacusSummit: a massive set of high-accuracy, high-resolution N-body simulations}",
    eprint = "2110.11398",
    archivePrefix = "arXiv",
    primaryClass = "astro-ph.CO",
    doi = "10.1093/mnras/stab2484",
    journal = "Mon. Not. Roy. Astron. Soc.",
    volume = "508",
    number = "3",
    pages = "4017--4037",
    year = "2021"
}

@article{Schaye:2023jqv,
    author = "Schaye, Joop and others",
    title = "{The FLAMINGO project: cosmological hydrodynamical simulations for large-scale structure and galaxy cluster surveys}",
    eprint = "2306.04024",
    archivePrefix = "arXiv",
    primaryClass = "astro-ph.CO",
    doi = "10.1093/mnras/stad2419",
    journal = "Mon. Not. Roy. Astron. Soc.",
    volume = "526",
    number = "4",
    pages = "4978--5020",
    year = "2023"
}

@article{Crocce:2006ve,
    author = "Crocce, M. and Pueblas, S. and Scoccimarro, R.",
    title = "{Transients from Initial Conditions in Cosmological Simulations}",
    eprint = "astro-ph/0606505",
    archivePrefix = "arXiv",
    doi = "10.1111/j.1365-2966.2006.11040.x",
    journal = "Mon. Not. Roy. Astron. Soc.",
    volume = "373",
    pages = "369--381",
    year = "2006"
}

@article{Scoccimarro:1997gr,
    author = "Scoccimarro, Roman",
    title = "{Transients from initial conditions: a perturbative analysis}",
    eprint = "astro-ph/9711187",
    archivePrefix = "arXiv",
    reportNumber = "CITA-97-42",
    doi = "10.1046/j.1365-8711.1998.01845.x",
    journal = "Mon. Not. Roy. Astron. Soc.",
    volume = "299",
    pages = "1097",
    year = "1998"
}

@article{Tassev:2013pn,
    author = "Tassev, Svetlin and Zaldarriaga, Matias and Eisenstein, Daniel",
    title = "{Solving Large Scale Structure in Ten Easy Steps with COLA}",
    eprint = "1301.0322",
    archivePrefix = "arXiv",
    primaryClass = "astro-ph.CO",
    doi = "10.1088/1475-7516/2013/06/036",
    journal = "JCAP",
    volume = "06",
    pages = "036",
    year = "2013"
}

@article{Feng:2016yqz,
    author = "Feng, Yu and Chu, Man-Yat and Seljak, Uros and McDonald, Patrick",
    title = "{FastPM: a new scheme for fast simulations of dark matter and haloes}",
    eprint = "1603.00476",
    archivePrefix = "arXiv",
    primaryClass = "astro-ph.CO",
    doi = "10.1093/mnras/stw2123",
    journal = "Mon. Not. Roy. Astron. Soc.",
    volume = "463",
    number = "3",
    pages = "2273--2286",
    year = "2016"
}

@article{He:2018ggn,
    author = "He, Siyu and Li, Yin and Feng, Yu and Ho, Shirley and Ravanbakhsh, Siamak and Chen, Wei and P{\'o}czos, Barnab{\'a}s",
    title = "{Learning to Predict the Cosmological Structure Formation}",
    eprint = "1811.06533",
    archivePrefix = "arXiv",
    primaryClass = "astro-ph.CO",
    doi = "10.1073/pnas.1821458116",
    journal = "Proc. Nat. Acad. Sci.",
    volume = "116",
    number = "28",
    pages = "13825--13832",
    year = "2019"
}

@article{Jamieson:2022lqc,
    author = "Jamieson, Drew and Li, Yin and de Oliveira, Renan Alves and Villaescusa-Navarro, Francisco and Ho, Shirley and Spergel, David N.",
    title = "{Field-level Neural Network Emulator for Cosmological N-body Simulations}",
    eprint = "2206.04594",
    archivePrefix = "arXiv",
    primaryClass = "astro-ph.CO",
    doi = "10.3847/1538-4357/acdb6c",
    journal = "Astrophys. J.",
    volume = "952",
    number = "2",
    pages = "145",
    year = "2023"
}

@inproceedings{AlvesdeOliveira:2020yix,
    author = "Alves de Oliveira, Renan and Li, Yin and Villaescusa-Navarro, Francisco and Ho, Shirley and Spergel, David N.",
    title = "{Fast and Accurate Non-Linear Predictions of Universes with Deep Learning}",
    booktitle = "{34th Conference on Neural Information Processing Systems}",
    eprint = "2012.00240",
    archivePrefix = "arXiv",
    primaryClass = "astro-ph.CO",
    month = "11",
    year = "2020"
}

@article{Jamieson:2024fsp,
    author = "Jamieson, Drew and Li, Yin and Villaescusa-Navarro, Francisco and Ho, Shirley and Spergel, David N.",
    title = "{Field-level emulation of cosmic structure formation with cosmology and redshift dependence}",
    eprint = "2408.07699",
    archivePrefix = "arXiv",
    primaryClass = "astro-ph.CO",
    doi = "10.1088/1475-7516/2025/03/072",
    journal = "JCAP",
    volume = "03",
    pages = "072",
    year = "2025"
}

@article{Takada:2013wfa,
    author = "Takada, Masahiro and Hu, Wayne",
    title = "{Power Spectrum Super-Sample Covariance}",
    eprint = "1302.6994",
    archivePrefix = "arXiv",
    primaryClass = "astro-ph.CO",
    doi = "10.1103/PhysRevD.87.123504",
    journal = "Phys. Rev. D",
    volume = "87",
    number = "12",
    pages = "123504",
    year = "2013"
}

@article{Li:2014sga,
    author = "Li, Yin and Hu, Wayne and Takada, Masahiro",
    title = "{Super-Sample Covariance in Simulations}",
    eprint = "1401.0385",
    archivePrefix = "arXiv",
    primaryClass = "astro-ph.CO",
    doi = "10.1103/PhysRevD.89.083519",
    journal = "Phys. Rev. D",
    volume = "89",
    number = "8",
    pages = "083519",
    year = "2014"
}

@article{Bagla:2008ki,
    author = "Bagla, J. S. and Prasad, Jayanti and Khandai, Nishikanta",
    title = "{Effects of the size of cosmological N-Body simulations on physical quantities - III: Skewness}",
    eprint = "0804.1197",
    archivePrefix = "arXiv",
    primaryClass = "astro-ph",
    doi = "10.1111/j.1365-2966.2009.14592.x",
    journal = "Mon. Not. Roy. Astron. Soc.",
    volume = "395",
    pages = "918",
    year = "2008"
}

@article{Jenkins:2013raa,
    author = "Jenkins, Adrian",
    title = "{A new way of setting the phases for cosmological multi-scale Gaussian initial conditions}",
    eprint = "1306.5968",
    archivePrefix = "arXiv",
    primaryClass = "astro-ph.CO",
    doi = "10.1093/mnras/stt1154",
    journal = "Mon. Not. Roy. Astron. Soc.",
    volume = "434",
    pages = "2094",
    year = "2013"
}

@article{Jenkins:2013nza,
    author = "Jenkins, Adrian and Booth, Stephen",
    title = "{Panphasia: a user guide}",
    eprint = "1306.5771",
    archivePrefix = "arXiv",
    primaryClass = "astro-ph.IM",
    month = "6",
    year = "2013"
}

@article{Hahn:2011uy,
    author = "Hahn, Oliver and Abel, Tom",
    title = "{Multi-scale initial conditions for cosmological simulations}",
    eprint = "1103.6031",
    archivePrefix = "arXiv",
    primaryClass = "astro-ph.CO",
    reportNumber = "SLAC-PUB-14463",
    doi = "10.1111/j.1365-2966.2011.18820.x",
    journal = "Mon. Not. Roy. Astron. Soc.",
    volume = "415",
    pages = "2101--2121",
    year = "2011"
}

@article{Kang:2026fwq,
    author = "Kang, Yuqi and Bin, Hu and Li, Dongxing and Hamann, Jan",
    title = "{TUNeS: Neural Emulation of Large-scale Structure Across Redshifts}",
    eprint = "2603.18165",
    archivePrefix = "arXiv",
    primaryClass = "astro-ph.CO",
    doi = "10.3847/1538-4357/ae8197",
    journal = "Astrophys. J.",
    volume = "1006",
    number = "2",
    pages = "214",
    year = "2026"
}

@article{Gorski:2004by,
    author = "G{\'o}rski, K. M. and Hivon, E. and Banday, A. J. and Wandelt, B. D. and Hansen, F. K. and Reinecke, M. and Bartelman, M.",
    title = "{HEALPix - A Framework for high resolution discretization, and fast analysis of data distributed on the sphere}",
    eprint = "astro-ph/0409513",
    archivePrefix = "arXiv",
    doi = "10.1086/427976",
    journal = "Astrophys. J.",
    volume = "622",
    pages = "759--771",
    year = "2005"
}

@article{Takahashi:2012em,
    author = "Takahashi, Ryuichi and Sato, Masanori and Nishimichi, Takahiro and Taruya, Atsushi and Oguri, Masamune",
    title = "{Revising the Halofit Model for the Nonlinear Matter Power Spectrum}",
    eprint = "1208.2701",
    archivePrefix = "arXiv",
    primaryClass = "astro-ph.CO",
    doi = "10.1088/0004-637X/761/2/152",
    journal = "Astrophys. J.",
    volume = "761",
    pages = "152",
    year = "2012"
}

@article{Leclercq:2020nmz,
    author = "Leclercq, F. and Faure, B. and Lavaux, G. and Wandelt, B. D. and Jaffe, A. H. and Heavens, A. F. and Percival, W. J. and No{\^u}s, Camille",
    title = "{Perfectly parallel cosmological simulations using spatial comoving Lagrangian acceleration}",
    eprint = "2003.04925",
    archivePrefix = "arXiv",
    primaryClass = "astro-ph.CO",
    doi = "10.1051/0004-6361/202037995",
    journal = "Astron. Astrophys.",
    volume = "639",
    pages = "A91",
    year = "2020"
}

@article{Blas:2011rf,
    author = "Blas, Diego and Lesgourgues, Julien and Tram, Thomas",
    title = "{The Cosmic Linear Anisotropy Solving System (CLASS) II: Approximation schemes}",
    eprint = "1104.2933",
    archivePrefix = "arXiv",
    primaryClass = "astro-ph.CO",
    reportNumber = "CERN-PH-TH-2011-082, LAPTH-010-11",
    doi = "10.1088/1475-7516/2011/07/034",
    journal = "JCAP",
    volume = "07",
    pages = "034",
    year = "2011"
}

@article{Bayer:2024egi,
    author = "Bayer, Adrian E. and Zhong, Yici and Li, Zack and DeRose, Joseph and Feng, Yu and Liu, Jia",
    title = "{The HalfDome multi-survey cosmological simulations: N-body simulations}",
    eprint = "2407.17462",
    archivePrefix = "arXiv",
    primaryClass = "astro-ph.CO",
    doi = "10.1088/1475-7516/2025/05/016",
    journal = "JCAP",
    volume = "05",
    pages = "016",
    year = "2025"
}

@article{Zeldovich:1969sb,
    author = "Zeldovich, Ya. B.",
    title = "{Gravitational instability: An Approximate theory for large density perturbations}",
    journal = "Astron. Astrophys.",
    volume = "5",
    pages = "84--89",
    year = "1970"
}

@article{Bartelmann:1999yn,
    author = "Bartelmann, Matthias and Schneider, Peter",
    title = "{Weak gravitational lensing}",
    eprint = "astro-ph/9912508",
    archivePrefix = "arXiv",
    doi = "10.1016/S0370-1573(00)00082-X",
    journal = "Phys. Rept.",
    volume = "340",
    pages = "291--472",
    year = "2001"
}

@article{Hivon:2001jp,
    author = "Hivon, E. and Gorski, K. M. and Netterfield, C. B. and Crill, B. P. and Prunet, S. and Hansen, F.",
    title = "{Master of the cosmic microwave background anisotropy power spectrum: a fast method for statistical analysis of large and complex cosmic microwave background data sets}",
    eprint = "astro-ph/0105302",
    archivePrefix = "arXiv",
    doi = "10.1086/338126",
    journal = "Astrophys. J.",
    volume = "567",
    pages = "2",
    year = "2002"
}

@article{LoVerde:2008re,
    author = "LoVerde, Marilena and Afshordi, Niayesh",
    title = "{Extended Limber Approximation}",
    eprint = "0809.5112",
    archivePrefix = "arXiv",
    primaryClass = "astro-ph",
    doi = "10.1103/PhysRevD.78.123506",
    journal = "Phys. Rev. D",
    volume = "78",
    pages = "123506",
    year = "2008"
}

@article{Schmalzing:1997uc,
    author = "Schmalzing, Jens and Gorski, Krzysztof M.",
    title = "{Minkowski functionals used in the morphological analysis of cosmic microwave background anisotropy maps}",
    eprint = "astro-ph/9710185",
    archivePrefix = "arXiv",
    doi = "10.1046/j.1365-8711.1998.01467.x",
    journal = "Mon. Not. Roy. Astron. Soc.",
    volume = "297",
    pages = "355",
    year = "1998"
}

@misc{Aubin2026sCOLA,
    author = {Aubin, Mayeul and Leclercq, Florent and Lavaux, Guilhem},
    title = {Evolving only the observed spacetime region: perfectly parallel lightcone simulations with {sCOLA}},
    year = {2026},
    eprint = {2610.26639},
    archivePrefix = {arXiv},
    primaryClass = {astro-ph.CO},
    doi = {10.48550/arXiv.2610.26639}
}

\end{document}